# AMISim: A Circuit-to-System Modeling Framework for Precise and Scalable Analog Matrix Inversion Architectures

Junbin Long[1,2], Saitao Zhang[1,2], and Zhong Sun[1,2,3*]
[1]Institute for Artificial Intelligence, [2]School of Integrated Circuits, Peking University, Beijing, China
[3]Beijing Advanced Innovation Center for Integrated Circuits, Beijing, China
[*]Corresponding author (e-mail: zhong.sun@pku.edu.cn)

***Abstract*—Matrix inversion (INV) is a key primitive in scientific computing, machine learning, and signal processing. Although recent progress has been made toward high-precision and scalable analog matrix inversion, there remains a lack of comprehensive tools for evaluating architectural performance, especially in the presence of hardware non-idealities. We present AMISim, a circuit-to-system modeling framework for high-precision and scalable analog INV architectures. AMISim integrates circuit-level and system-level models to capture the impact of hardware non-idealities on computational accuracy, as well as the influence of parameter configurations on overall system performance. The framework evaluates key metrics including area, latency, and energy from the circuit level to the system level. The framework is validated against SPICE, demonstrating close output agreement and substantial simulation speedups. A Kalman-filter case study evaluated using AMISim further shows that analog INV achieves 12.9× and 3.6× speedups and 24.4× and 3.8× higher energy efficiencies over CPU and GPU solvers, respectively, at comparable solution accuracy. These results demonstrate AMISim’s effectiveness for early-stage evaluation of analog INV systems.**

## I. INTRODUCTION

Matrix inversion is a fundamental operation in scientific computing [1], machine learning [2], optimization [3], and Kalman filtering [4]. Conventional digital solvers incur substantial computational [5] and data-movement overheads [6], motivating in-memory analog computing, which exploits non-volatile storage and massive parallelism of resistive memories [7][8] for computational acceleration. Analog matrix inversion (INV) offers low computational complexity [9] and reduced data movement [10], but its practical accuracy and scalability are limited by hardware non-idealities. Although prior work has explored high-precision [11][12] and large-scale [13] analog computing, overall system performance depends on numerous circuit- and architecture-level factors, making accurate early-stage simulation essential for evaluating and optimizing design choices. Existing system-level simulators predominantly focus on matrix-vector multiplication (MVM)-centric architectures [14]–[23] and lack the modeling capabilities required to comprehensively evaluate high-precision, scalable INV systems.

Compared to MVM, the INV circuit inherently involves global feedback [9], which fundamentally changes both circuit behavior and the associated simulation challenges. Furthermore, high-precision and scalable INV architectures typically incorporate iterative procedures, matrix bit-slicing, and block-wise processing [12][13], introducing additional factors that impact system performance. These characteristics highlight the urgent need for a dedicated modeling framework to accurately evaluate and optimize such systems.

In this work, we propose AMISim (Analog Matrix Inversion Simulation Framework), a modeling framework that simulates analog matrix inversion architectures from circuit to system level and evaluates their performance across multiple aspects. Our main contributions are summarized as follows:

- We develop an accurate circuit-level model for INV, using circuit equations to capture the impact of non-idealities on computational accuracy. Based on high-precision and scalable INV algorithms, and by integrating essential digital modules, we extend the circuit-level model to a system-level framework.
- We establish a comprehensive evaluation framework spanning device, circuit, module, and system levels to assess key performance metrics of INV architectures, including area, latency, and energy.
- AMISim’s steady-state accuracy and settling-time predictions are extensively validated against SPICE across different matrix sizes, condition numbers, and non-ideality settings.
- Using AMISim, we evaluate analog matrix inversion in a Kalman-filter case study and benchmark it against digital approaches, demonstrating improvements in both computational efficiency and energy efficiency.

## II. BACKGROUND

### *A. The INV Circuit*

As shown in Fig. 1(a), the INV circuit [24], composed of a resistive memory array and operational amplifiers (OPAs) with global feedback, can solve the matrix equation

$$\boldsymbol{A}\boldsymbol{x} = \boldsymbol{b}. \tag{1}$$

Here, $\boldsymbol{A}$ is an $N \times N$ conductance matrix, where each element $A_{ij}$ is mapped to the conductance at the $i$-th row and $j$-th column. Let the input voltage satisfy $\boldsymbol{b} = -G_0\boldsymbol{v}_{in}$, where $\boldsymbol{v}_{in}$ is an $N \times 1$ vector composed of $V_{in,i}$ and $G_0$ denotes the unit conductance. According to Kirchhoff’s law, the INV circuit satisfies $G_0\boldsymbol{v}_{in} + \boldsymbol{A}\boldsymbol{v}_{out} = \boldsymbol{0}$, where $\boldsymbol{v}_{out}$ is an $N \times 1$ vector composed of $V_{out,j}$. The circuit output corresponds to the solution of Eq. (1), *i.e.*, $\boldsymbol{x} = \boldsymbol{v}_{out} = -\boldsymbol{A}^{-1}G_0\boldsymbol{v}_{in} = \boldsymbol{A}^{-1}\boldsymbol{b}$. As a result, the INV operation, as a fundamental primitive, is realized by the INV circuit.

To enable the solution of matrix equations with both positive and negative elements, the $kj$-shift method is adopted, allowing real-valued INV to be implemented using a positive-conductance INV circuit [25], as shown in Fig. 1(b). Specifically, when matrix $\boldsymbol{A}$ in Eq. (1) is real-valued, an all-ones matrix $\boldsymbol{J} = \boldsymbol{j}\boldsymbol{j}^{\mathrm{T}}$ and a scalar coefficient $k$ are introduced as a bias, shifting $\boldsymbol{A}$ to a positive matrix $\boldsymbol{X} = \boldsymbol{A} + k\boldsymbol{J}$. As illustrated in Fig. 1(b), *kj*-shift transforms the real-valued INV problem into an equivalent positive-valued, expanded INV problem, with only the overhead of adding one extra row and one extra column to the original array. Compared with the conventional dual-array differential approach [1][24], *kj*-shift significantly reduces the hardware overhead for real-valued INV.

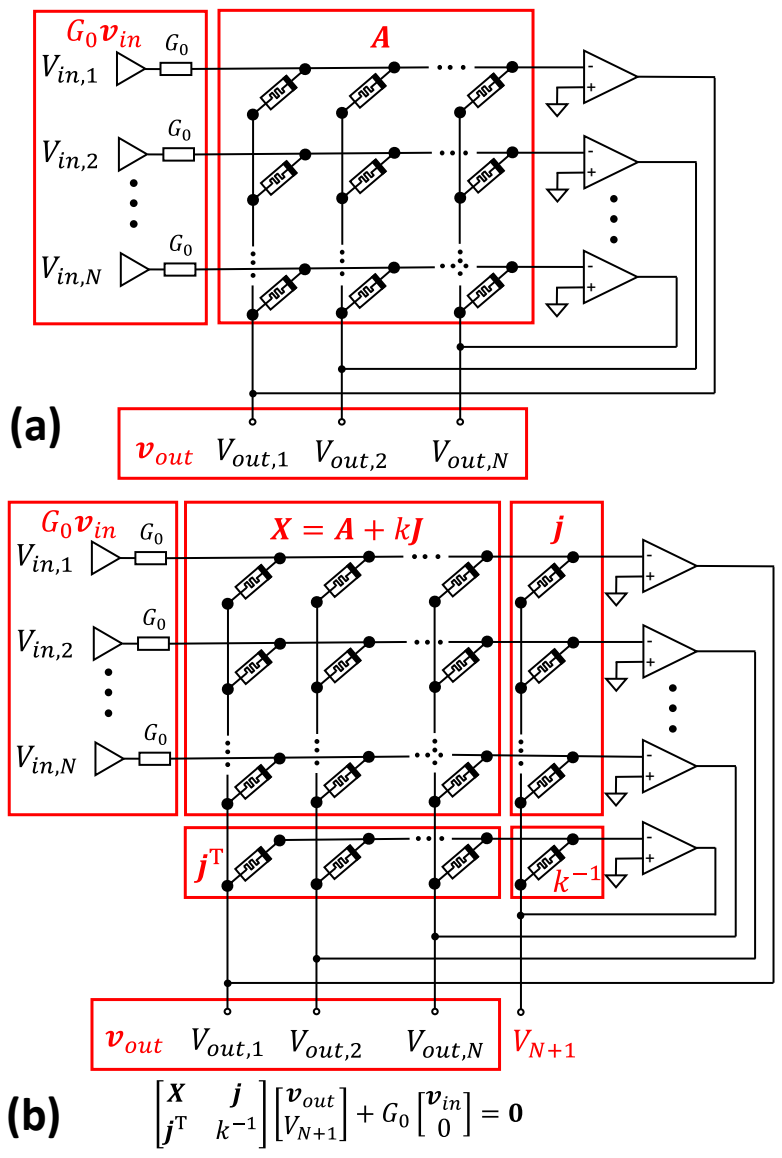

Fig. 1. Schematic of (a) the positive-valued INV circuit and (b) the real-valued INV circuit using *kj*-shift.

### *B. Related work*

In recent years, various system-level simulation platforms have been developed for resistive memory-based analog computing. However, most primarily target MVM-centric workloads, especially neural network acceleration on cross-point arrays. Frameworks such as MNSIM [14] and NeuroSim [18] provide hierarchical or circuit-level models for evaluating devices, circuits, and architectures, with MVM serving as the fundamental computational primitive.

Likewise, representative processing-in-memory (PIM) accelerators, including PRIME [15], ISAAC [16], PipeLayer [17], PUMA [19], and TIME [20], map convolutional and fully connected layers into sequences of MVM operations. More recent tools, such as FADESIM [21], improve modeling flexibility, scalability, and non-ideality analysis, but remain optimized for neural network inference or training. Recent high-fidelity tools further improve array-level accuracy and scalability: a scalable solver was developed for large resistive random-access memory (RRAM) arrays under coupled I–V nonlinearity, IR-drop, and noise [22], while X-Sim combines physics-based device modeling with explicit parasitics for SPICE-level simulation and design-space exploration [23]. However, both mainly focus on crossbar-level behavior and device–circuit interactions rather than the closed-loop dynamics and architecture-level execution of analog matrix inversion.

In contrast, INV introduces global circuit feedback, whose settling behavior directly determines computation latency, while high-precision and large-scale INV architectures further involve iterative refinement, block-wise decomposition, and intermediate data dependencies. However, the integration of these circuit- and architecture-level mechanisms into a single simulation framework remains unexplored. Existing MVM-oriented frameworks cannot adequately capture its error propagation, convergence behavior, and performance under realistic non-idealities. Therefore, dedicated system-level simulation tools are needed for accurate evaluation of INV-centric architectures.

## III. ARCHITECTURE OF AMISIM

### *A. Circuit-Level Modeling*

To model the accuracy degradation of the INV circuit, we incorporate device-, interconnect-, and peripheral-level non-idealities into the circuit schematic in Fig. 2. Device variation caused by stochastic resistive-memory programming is modeled by sampling the actual conductance as $G_{ij} \sim N(G_{target,ij}, \sigma_G^2)$, where $G_{target,ij}$ and $\sigma_G$ denote the target conductance and programming deviation, respectively [26]. Thermal noise is represented by a zero-mean Gaussian voltage source connected in series with each device, $n_{ij} \sim N(0, 4KT\Delta f / G_{ij})$, where $K$ is the Boltzmann constant, $T$ is the absolute temperature, and $\Delta f$ is the equivalent noise bandwidth [27][28]. IR-drop is modeled by inserting uniform wire resistances $r_1 = 1/g_1$ and $r_2 = 1/g_2$ into the row and column interconnects, respectively [29][30]. For an $r$-bit converter with reference voltage $V_{ref}$, the quantization step is $\Delta = V_{ref}/(2^r - 1)$, and a voltage $V_q$ is quantized as $V_q = round(V_q/\Delta) \cdot \Delta$ [31]. Accordingly, the digital-to-analog converter (DAC) and analog-to-digital converter (ADC) quantization operations are expressed as

$$
\begin{aligned}
V_{in,i} &= round(\frac{V_{DAC_{in},i}}{\Delta}) \cdot \Delta, \\
V_{ADC_{out},j} &= round(\frac{V_{out,j}}{\Delta}) \cdot \Delta
\end{aligned}
\tag{2}
$$

where $V_{DAC_{in},i}$ and $V_{ADC_{out},j}$ denote the DAC input and ADC output voltages, respectively, while $V_{in,i}$ and $V_{out,j}$ represent the input and output voltages of the array. The OPA input offset is modeled by combining process variation and temperature drift [32]:

$$
V_{os,i} = V_{os,nom} + N(0, \sigma_{os}^2) + k_T(T - T_{ref}) \tag{3}
$$

where $V_{os,nom}$, $\sigma_{os}$, and $k_T$ denote the nominal offset, random-offset standard deviation, and temperature coefficient, respectively. Based on the OPA virtual-short condition, the offset is incorporated into the circuit model by enforcing $V_{iN} = V_{os,i}$.

With these non-idealities embedded into the circuit, we apply Kirchhoff’s current law to every $V_{ij}$ and $U_{ij}$ node in Fig. 2. For the first and $N$-th columns, the $V_{ij}$-node equations are

$$
\begin{gathered}
G_{i1}(U_{i1} - V_{i1} - n_{i1}) = g_1(V_{i1} - V_{i,2}) + \frac{g_1 G_0}{g_1 + G_0}(V_{i1} - V_{in,i} - n_{0i}) \\
G_{iN}(U_{iN} - V_{iN} - n_{iN}) = g_1(V_{iN} - V_{i,N-1})
\end{gathered}
\tag{4}
$$

where $n_{0i}$ denotes the thermal noise associated with the unit conductance $G_0$. For the remaining columns,

$$
G_{ij}(U_{ij} - V_{ij} - n_{ij}) = g_1(V_{ij} - V_{i,j+1}) + g_1(V_{ij} - V_{i,j-1}). \tag{5}
$$

Similarly, the node equations for all $U_{ij}$ nodes are given by

$$
G_{ij}(V_{ij} + n_{ij} - U_{ij}) = g_2(U_{ij} - U_{i+1,j}) + g_2(U_{ij} - U_{i-1,j}). \tag{6}
$$

When $i = N$, $U_{N+1,j}$ denotes the output voltage $V_{out,j}$. Eqs. (4)–(6) jointly incorporate device variation, thermal noise, wire resistance, DAC quantization, and OPA offset. We eliminate the intermediate node variables, assemble the equations into a unified linear system, and solve it efficiently using a Jacobian matrix independent of the unknown variables [33]. Finally, applying the ADC quantization in Eq. (2) to the solved $V_{out,j}$ produces the INV circuit output accounting for all considered non-idealities.

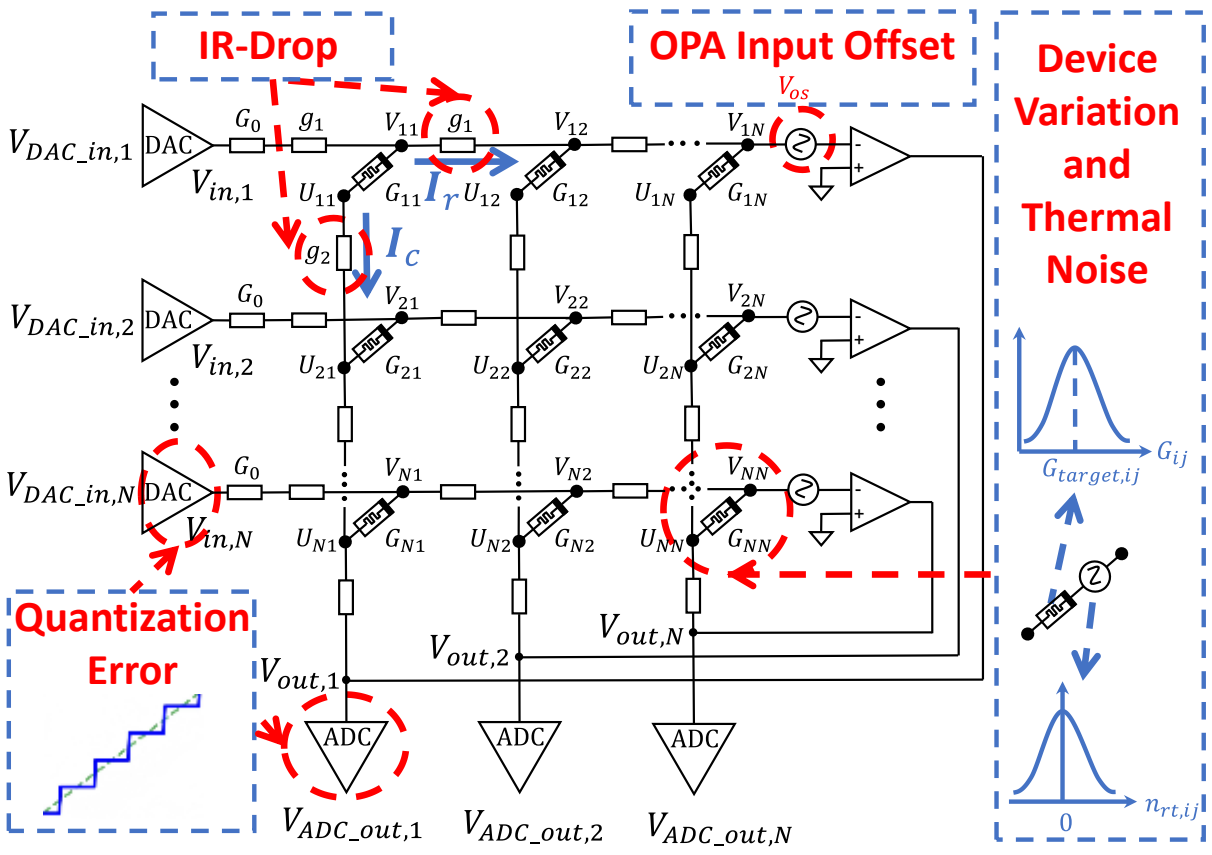

Fig. 2. Schematic of the INV circuit with major non-idealities, including device variation, thermal noise, DAC/ADC quantization errors, IR-drop, and OPA offset.

### B. *System-Level Modeling*

Hardware non-idealities limit the accuracy and scalability of analog INV circuits. Prior work has proposed HP-INV [12] and BlockAMC [13] to address these challenges through iterative refinement and block-wise decomposition, respectively. AMISim integrates these algorithms with the circuit-level models incorporating non-idealities to enable system-level modeling of high-precision and scalable INV architectures. Specifically, HP-INV (Fig. 3(a)) iteratively combines low-precision INV (LP-INV) with high-precision MVM (HP-MVM), since INV cannot be directly bit-sliced. LP-INV is implemented by the circuit in Fig. 2, while HP-MVM quantizes matrix $\boldsymbol{A}$ into $N_{slices}$ weighted $B$-bit slices and reconstructs the result through shift-and-add operations, providing a nominal representation width of $B \times N_{slices}$ bits. In the HP-INV algorithm, the initial residual is set to $\boldsymbol{b}$. In each iteration, the solution update $\Delta\boldsymbol{x}_k$ is first obtained by performing LP-INV using the most significant bit slice $\boldsymbol{A}_0$ and the current residual $\boldsymbol{r}_k$, and then the residual update $\Delta\boldsymbol{r}_k$ is computed by performing HP-MVM using the bit-sliced matrix $\boldsymbol{A}$ and the solution update $\Delta\boldsymbol{x}_k$. The iteration terminates when the $\ell_2$-norm of the residual falls below the prescribed tolerance $2^{-P}$.

For scalability, BlockAMC [13] decomposes a large-scale INV problem into smaller INV and MVM operations, as shown in Fig. 3(b). The original matrix is partitioned into $\boldsymbol{A}_{11}$, $\boldsymbol{A}_{12}$, $\boldsymbol{A}_{21}$, and $\boldsymbol{A}_{22}$, and the solution is obtained sequentially through three INV operations and two MVM operations, with $\boldsymbol{A}_{11}$ reused in two INV steps. Since the maximum practical INV block size is limited by hardware, INV blocks are recursively decomposed until they fit the minimum $N_0 \times N_0$ array, while the corresponding off-diagonal blocks are evaluated by MVM. Therefore, an $N \times N$ problem requires $\log_2(N/N_0)$ recursive levels, enabling scalable INV using fixed-size circuit blocks.

In AMISim, the computational flows of HP-INV and BlockAMC are implemented with the circuit-level models and the required digital modules, forming the system-level model in Fig. 4. Circuit-model outputs are propagated through block computations and iterative updates, allowing the effects of hardware non-idealities on system-level accuracy and convergence to be evaluated. The modeled architecture comprises a controller, memory for intermediate data and results, an arithmetic logic unit (ALU) with adders and shift-and-add units, and analog components shared by LP-INV and HP-MVM, including DACs, ADCs, OPAs, and cross-point arrays.

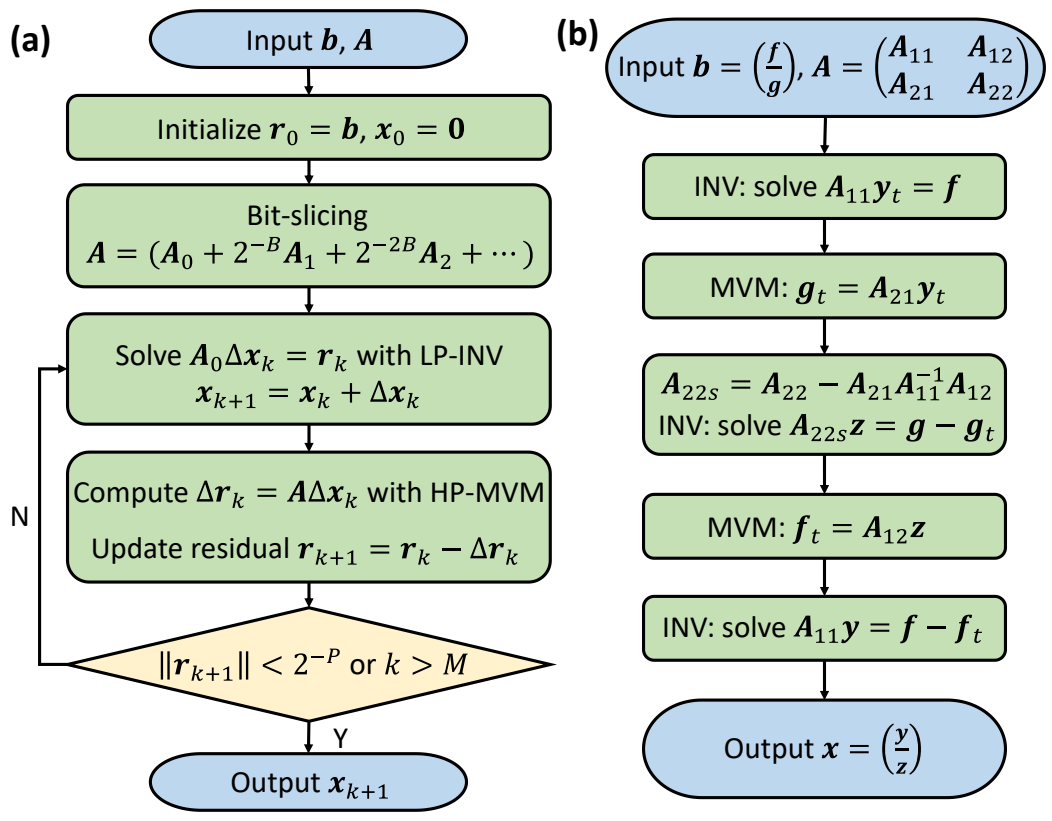

Fig. 3. Flowchart of the (a) HP-INV and (b) BlockAMC. P and M denote the target precision and the maximum number of iterations, respectively.

In AMISim, data from memory are first processed by a large-scale LP-INV module. If the matrix contains negative elements, the *kj*-shift technique is applied. Subsequently, the BlockAMC algorithm is employed to decompose large-scale LP-INV into LP-INV blocks and HP-MVM blocks, and is recursively applied to further partition the LP-INV blocks until minimum block size is reached. HP-MVM blocks are directly partitioned to the minimum size and further decomposed into LP-MVM slices via bit-slicing, which are executed in parallel across $N_{slices}$ arrays. Due to the sequential execution of BlockAMC and the identical component composition of MVM and INV circuits, all minimum-size blocks reuse the same arrays and peripheral modules, as shown in Fig. 4(c). The ALU is responsible for performing addition/subtraction on intermediate results and dispatching inputs to LP-INV or HP-MVM blocks according to the algorithm flow. A shift-and-add unit in the ALU aggregates the LP-MVM bit slices to produce the result of a minimum-size HP-MVM block. After recursively computing the results of small-scale LP-INV and HP-MVM blocks to obtain the large-scale LP-INV result $\Delta\boldsymbol{x}_k$, it is sent to the ALU to update $\boldsymbol{x}_{k+1}$, and to the HP-MVM module to compute $\Delta\boldsymbol{r}_k$.

Within the HP-MVM module, quantization and bit-slice encoding can ensure all elements of the conductance matrix are non-negative. Similarly, HP-MVM results are obtained through block-wise computation and shift-and-add accumulation, and used to update $\boldsymbol{r}_{k+1}$. Both $\boldsymbol{x}_{k+1}$ and $\boldsymbol{r}_{k+1}$ are stored in the memory module. One iteration is thus completed, after which the ALU checks convergence. Upon convergence, the total number of iterations reaches $N_{cycles}$.

## IV. PERFORMANCE MODELS

To evaluate the high-precision, scalable INV architecture shown in Fig. 4, we develop performance models in AMISim that span from circuit components to the system level, as illustrated in Fig. 5.

### A. *Performance of Circuit-Level Modules*

***The MVM Circuit.*** The LP-MVM circuit comprises DACs, resistive-memory arrays, transimpedance amplifiers (TIAs), and ADCs, as shown in Fig. 5(a). We adopt established component models [34]–[36] to estimate their area, latency, and energy. DAC and ADC metrics are scaled with technology node and resolution; array area and read latency are obtained from the cell geometry and interconnect RC model in NVSim [34], while array energy includes both capacitive charging and resistive conduction. Array-programming latency and energy are also included, assuming one-step row-wise programming with 100 ns per row [37]. TIA metrics are derived from the underlying OPA model [35]. The component-level results are then aggregated to obtain the area, latency, and energy of one LP-MVM operation.

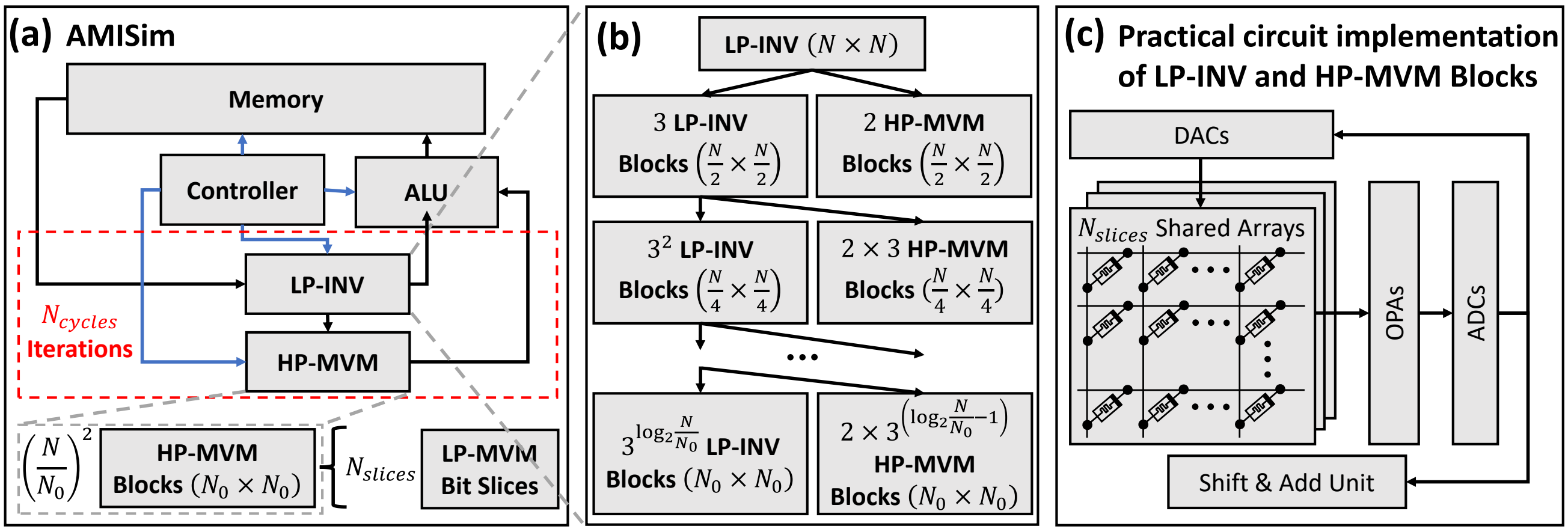

Fig. 4. Architecture of AMISim. (a) Top-level structure of AMISim with the HP-INV algorithm. The black arrows indicate the data flow, while the blue arrows represent the control relationships between the controller and the other modules. (b) Large-scale LP-INV with the BlockAMC algorithm, with the number and size of the blocks indicated. (c) Reusable circuit modules for implementing minimum-block computation.

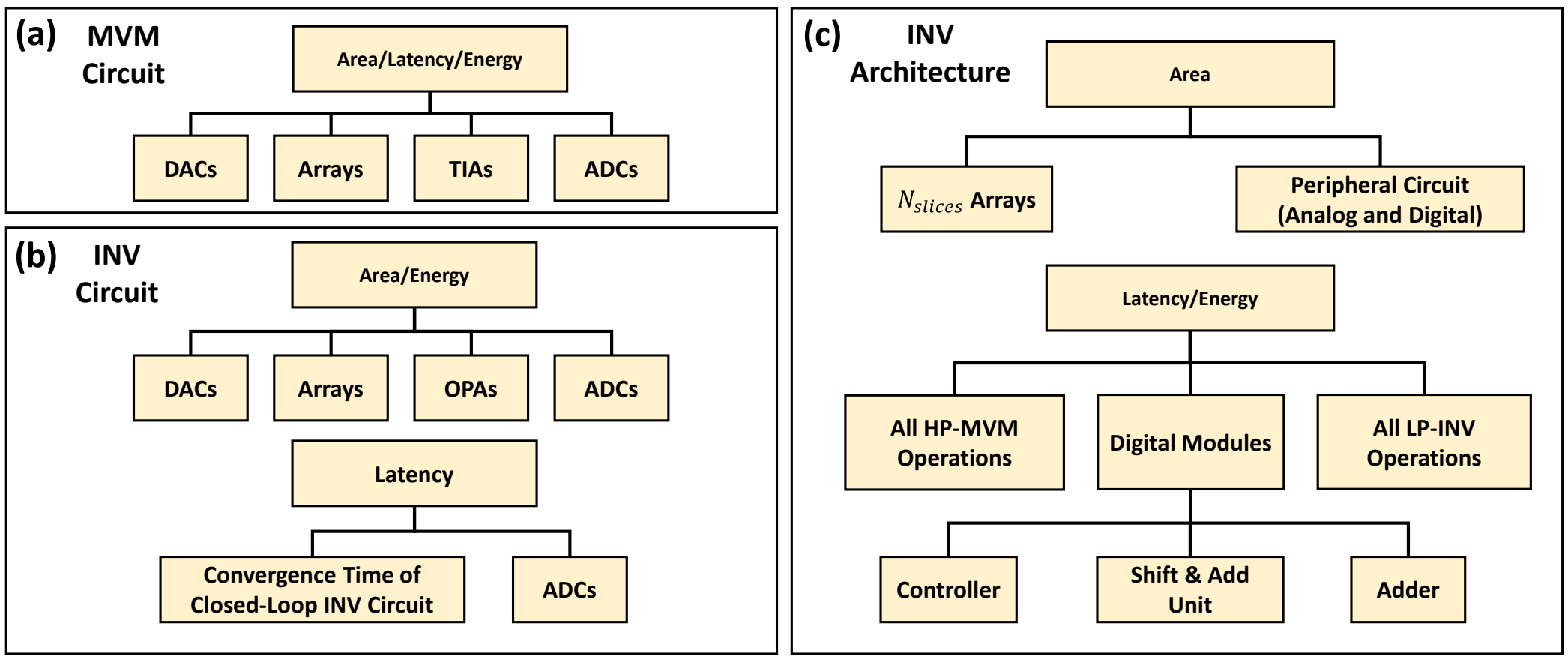

Fig. 5. Performance models of (a) the MVM circuit, (b) the INV circuit, and (c) the INV architecture.

***The INV Circuit.*** The LP-INV circuit consists of DACs, resistive memory arrays, operational amplifiers (OPAs), and ADCs. As shown in Fig. 5(b), its total area is obtained by summing the areas of these components, each of which is estimated using the same methodology as that adopted for the MVM circuit. Unlike the open-loop MVM datapath, the INV circuit operates with global feedback; consequently, its latency is determined primarily by the closed-loop convergence time rather than solely by the delays of the array and peripheral circuits. The total INV latency is modeled as the sum of the closed-loop settling time and the ADC readout time. The settling time corresponds to the convergence of the circuit shown in Fig. 1(a), and depends on the smallest eigenvalue of matrix $\boldsymbol{M} = \boldsymbol{U}\boldsymbol{A}$, where $\boldsymbol{U} = diag(1/(G_0 + \sum_j A_{1j}), \cdots, 1/(G_0 + \sum_j A_{Nj}))$ [9]. The convergence time can be calculated by

$$\tau = \frac{1}{\lambda_{M,min} L_0 \omega_0} \log \frac{\sqrt{\boldsymbol{x}^{*\mathrm{T}} \boldsymbol{b}}}{\epsilon} \tag{7}$$

where $\lambda_{M,min}$ is the smallest eigenvalue of $\boldsymbol{M}$, $L_0$ and $\omega_0$ denote the DC open-loop gain and the 3-dB bandwidth of the OPA, respectively, $\boldsymbol{x}^*$ is the ideal solution of Eq. (1), and $\epsilon$ is the computational accuracy of the INV circuit, which can be obtained from the non-ideality model of the INV circuit in Section III-A. Once the latency of the INV circuit is obtained, its energy consumption is calculated as the product of the power of each component and the total latency. The power of each component is computed in the same manner as in the MVM circuit.

***Digital Modules.*** As shown in Fig. 5(c), the digital modules comprise the controller, adders, and shift-and-add units. The adder and shift-and-add models are adopted from NeuroSim [18], while the controller is modeled at the gate level, with area, delay, and power estimated using layout-aware geometry, the Horowitz RC model [38], and switching-capacitance and off-current models, respectively.

## B. *System-Level Performance*

Based on the performance models of the circuit modules discussed above, we extend the analysis to the system level to evaluate the overall performance of the high-precision and scalable INV architecture. Due to the serial dataflow described in Section III-B, the hardware only requires $N_{slices}$ shared arrays and their associated peripheral circuits. The total area of the INV architecture is given by summing all hardware components.

In terms of latency and energy, we need to count the number of required HP-MVM and LP-INV operations. Based on the architecture discussed in Section III-B, the number of HP-MVM and LP-INV operations required per iteration can be derived as $N_{MVM} = 3(N/N_0)^2 - 2(N/N_0)^{log_2 3}$ and $N_{INV} = (N/N_0)^{log_2 3}$, respectively [12]. As all slices perform MVM operations in parallel, the total latency of all HP-MVM and LP-INV operations over $N_{cycles}$ iterations is $t_{analog} = N_{cycles}(N_{MVM}t_{MVM} + N_{INV}t_{INV})$, where $t_{MVM}$ and $t_{INV}$ denote the latency of the MVM circuit and the INV circuit obtained in Section IV-A, respectively. The total energy for completing all LP-INV and HP-MVM operations is given by $E_{analog} = N_{cycles}(N_{slices}N_{MVM}E_{MVM} + N_{INV}E_{INV})$, where $E_{MVM}$ and $E_{INV}$ denote the energy of the MVM circuit and the INV circuit obtained in Section IV-A, respectively. By adding the latency and energy consumption of digital modules, such as the controller, adders, and shift-and-add units, required for other operations to $t_{analog}$ and $E_{analog}$, respectively, the total latency and energy of the INV architecture can be obtained.

To facilitate user customization and architectural exploration, AMISim organizes LP-INV and MVM as computational operators. In the current implementation, HP-INV and BlockAMC invoke these operators using the RRAM-based circuit models described above as the default backends. Parameters such as array size, non-ideality settings, and bit-slicing configuration can be specified at the operator level. Users can extend the framework with custom evaluators by implementing the corresponding operator routines with consistent matrix/vector input-output interfaces and providing their associated area, latency, and energy models. This allows, for example, the residual MVM in HP-INV and the inter-block MVM in BlockAMC to use different evaluators without changing the high-level algorithm flow.

## V. VALIDATION AND BENCHMARK

This section validates AMISim’s circuit-level steady-state accuracy and closed-loop settling-time models against SPICE and further compares its predictions with published hardware results. Building on the circuit-level validation, we validate the system-level modeling flow by integrating the validated circuit primitives. AMISim is implemented in Python and executed on a single-socket Intel Xeon Gold 6330 CPU, with NumPy serving as the numerical computing library.

### *A. SPICE Validation and Runtime Comparison*

To validate AMISim's capability to model the steady-state behavior of the INV circuit, we compare its simulated outputs against LTspice DC operating-point simulations of the circuit shown in Fig. 2. AMISim and SPICE use identical matrices, input vectors, mapped conductances, and sampled non-idealities. The benchmark comprises 1,300 circuit cases: 600 size–condition-number cases ($N \in \{4, 8, 16, 32, 64\}$, $\kappa(\boldsymbol{A}) \in \{2, 5, 10, 25, 50, 100\}$, and 20 matrices per pair), 500 one-factor-at-a-time cases covering five severity levels of the non-idealities listed in Table I, and 200 jointly randomized cases. We set the conductance range of the resistive memory to 5–200 μS, with nominal device variation defined as 3% of the maximum conductance [39]. In the noise model, the temperature is set to 300 K, and the equivalent noise bandwidth is scaled relative to the OPA’s 3-dB bandwidth, with the nominal value set to $f_{3dB}$. As shown in Fig. 6(a)–(c), AMISim closely reproduces the SPICE output voltages and achieves low median and 95th-percentile (P95) model-to-SPICE errors across the evaluated design space, with the P95 value indicating that 95% of the evaluated cases have errors below this threshold. Meanwhile, Fig. 6(d) shows that AMISim substantially reduces simulation time.

TABLE I. NON-IDEALITY PARAMETER SETTINGS FOR THE ONE-FACTOR-AT-A-TIME VALIDATION.

| Non-ideality | Ideal | Low | Nominal | High | Extreme |
|---|---|---|---|---|---|
| Wire resistance (Ω) | $1 \times 10^{-6}$ | 1.0 | 2.0 | 4.53 [41] | 8.0 |
| Device variation (%) | 0 | 1 | 3 | 5 | 10 |
| OPA input-offset (mV) | 0 | 0.1 | 0.3 | 0.5 | 1.0 |
| DAC/ADC resolution (bit) | 24 | 12 | 10 | 8 | 6 |
| Equivalent noise bandwidth ($\times f_{3dB}$) | 0 | 0.5 | 1.0 | 2.0 | 4.0 |

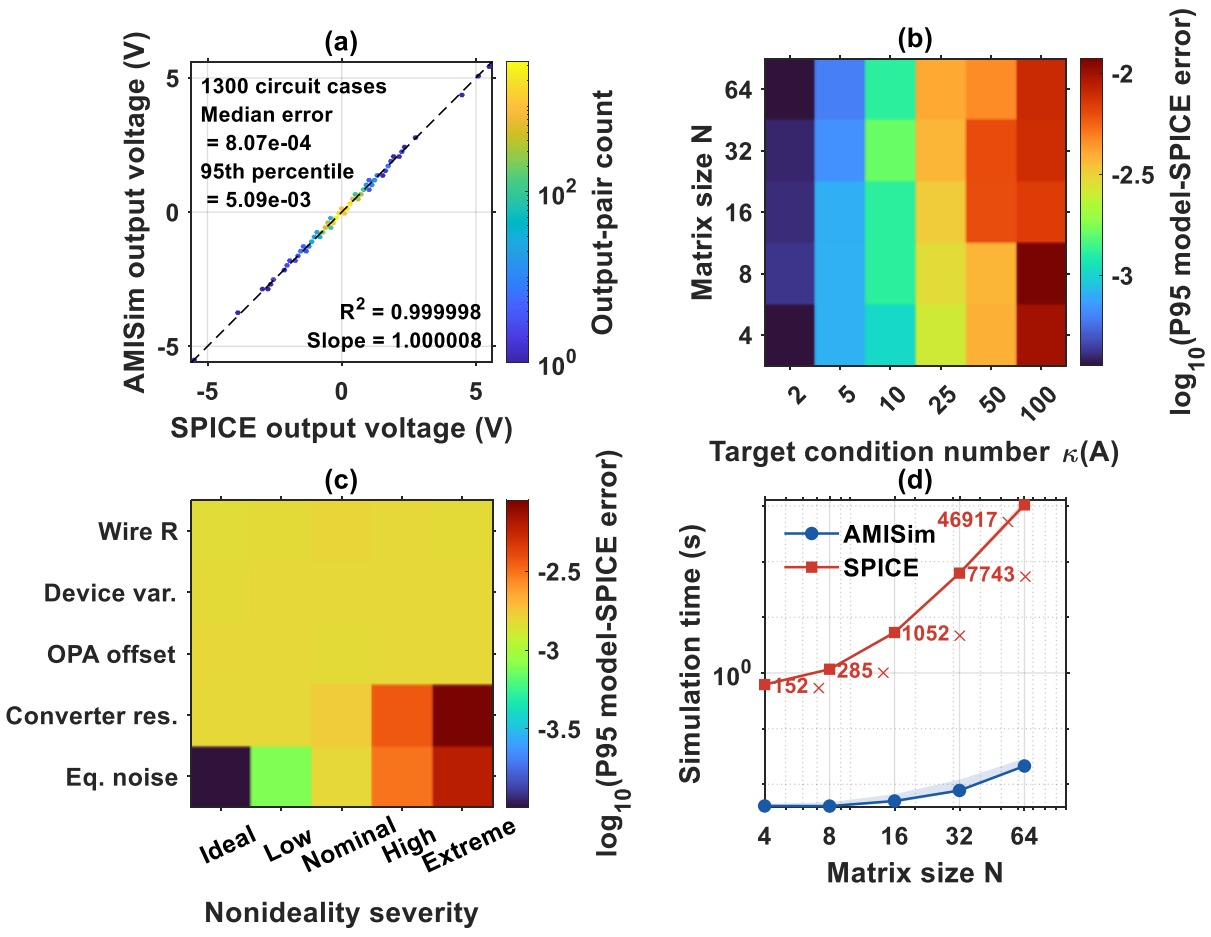

Fig. 6. AMISim–SPICE accuracy and runtime. (a) Hexagonal-bin parity plot of matched output voltages, where color denotes the output-pair count in each bin. (b) Size–condition-number sweep under nominal non-idealities, with color encoding the P95 relative $\ell_2$ errors. (c) One-factor-at-a-time sweep over five non-idealities and severity levels. (d) Wall-clock simulation time versus matrix size. The curves show median runtime, and the shaded bands indicate the P10–P90 range.

To validate the AMISim latency model, we compare its predicted closed-loop convergence time against that extracted from LTspice transient simulations. For this validation experiment, the operational-amplifier parameters are adopted from the commercial high-speed OPA690 [40] to provide a concrete SPICE reference. In practical design evaluations, these parameters can be replaced with those of an on-chip OPA. We further evaluate the closed-loop settling-time model using 360 transient cases spanning $N \in \{2, 4, 8, 16, 32, 64\}$ and $\kappa(\boldsymbol{A}) \in \{2, 5, 10, 25, 50, 100\}$, with ten matrices per pair. Fig. 7(a) shows low settling-time errors relative to SPICE at matched accuracy. While latency is validated against circuit-level simulations, energy is estimated analytically using the component power models in Section IV-A. Total energy is accumulated over all active components according to the validated execution flow and latency. Although hardware measurements are unavailable, the literature-calibrated power models and SPICE-validated timing provide a credible basis for system-level energy estimation.

To further validate AMISim, we compare the statistical distribution of its simulation errors with previously published hardware results. Under the same matrix size and condition number as those used in [12], the distribution of relative errors between the AMISim circuit-level simulation results and the ideal matrix inversion results (Fig. 7(b)) shows close agreement with that reported in the hardware measurements, providing additional evidence for the validity of AMISim.

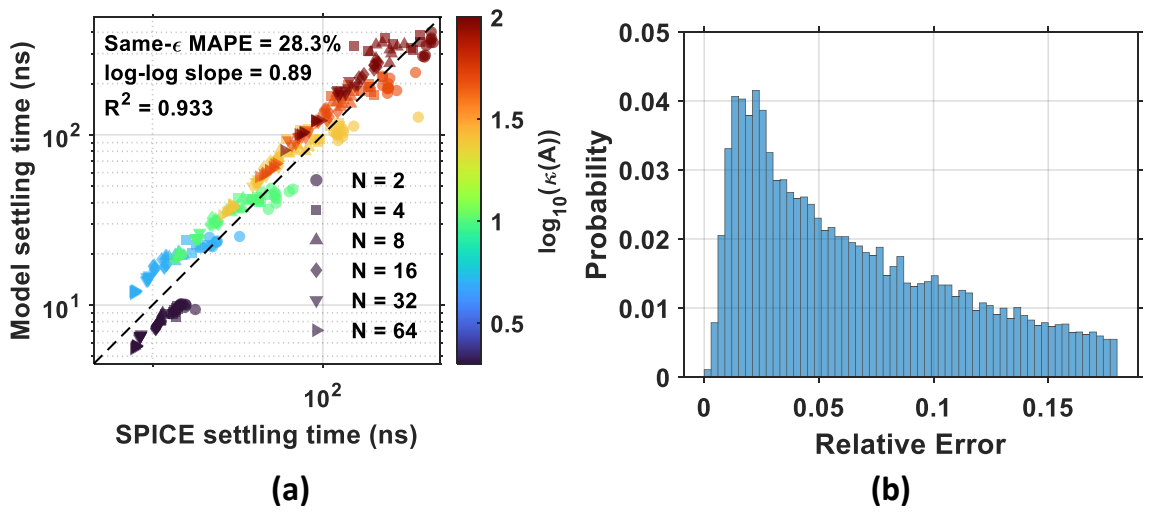

Fig. 7. (a) AMISim-predicted versus SPICE settling times, evaluated at the same error threshold. (b) Relative-error distribution obtained from AMISim Monte Carlo simulations for 500 4×4 matrices with $\kappa(\boldsymbol{A})=1.6$.

## *B. Comparison with Existing Frameworks*

Table II compares AMISim with representative simulation frameworks for in-memory analog computing. NeuroSim and MNSIM mainly evaluate MVM-based neural-network accelerators, while FADESIM, Chen *et al.*'s solver [22], and X-Sim [23] focus on high-fidelity modeling of open-loop cross-point arrays under coupled non-idealities. While Chen *et al.*'s solver [22] and X-Sim [23] explicitly model I–V nonlinearity, a linear-conductance approximation is also reasonable for analog computation, supported by the approximately Ohmic behavior experimentally observed in filamentary RRAM devices over the read-voltage range [42]. Accordingly, AMISim models devices as linear conductances while accounting for programming errors as a key device-level non-ideality. Mannocci *et al.* [43] developed a circuit simulator for closed-loop analog linear algebra, capturing circuit dynamics and the effects of quantization, array variability, and finite amplifier gain. However, their framework does not explicitly consider other non-idealities or provide system-level evaluation of high-precision and large-scale INV architectures. AMISim integrates HP-INV and BlockAMC with circuit models incorporating hardware non-idealities, enabling unified circuit-to-system evaluation of computational accuracy, area, latency, and energy.

# VI. APPLICATION

In this section, we apply AMISim to INV within Kalman filtering (KF) to demonstrate AMISim's system-level performance evaluation capability. The Kalman gain is computed as $\boldsymbol{K} = \boldsymbol{C}_\theta \boldsymbol{B}^{\mathrm{T}}(\boldsymbol{B}\boldsymbol{C}_\theta \boldsymbol{B}^{\mathrm{T}} + \boldsymbol{C}_\beta)^{-1}$, where $\boldsymbol{B}$, $\boldsymbol{C}_\theta$, and $\boldsymbol{C}_\beta$ denote the measurement matrix, prior state covariance, and measurement noise covariance, respectively [4]. Exploiting covariance symmetry, the gain computation can be reformulated as $(\boldsymbol{B}\boldsymbol{C}_\theta \boldsymbol{B}^{\mathrm{T}} + \boldsymbol{C}_\beta)\boldsymbol{K}^{\mathrm{T}} = \boldsymbol{B}\boldsymbol{C}_\theta$, which maps to Eq. (1) through column-wise decomposition of $\boldsymbol{B}\boldsymbol{C}_\theta$. The state update in KF is given by $\boldsymbol{\theta}_{n|n} = \boldsymbol{H}\boldsymbol{\theta}_{n-1|n-1} + \boldsymbol{K}(\boldsymbol{x}_n - \boldsymbol{B}\boldsymbol{H}\boldsymbol{\theta}_{n-1|n-1})$, where $\boldsymbol{H}$ is the state transition matrix, $\boldsymbol{x}_n$ is the measurement vector, and $\boldsymbol{\theta}_{n-1|n-1}$ is the posterior state estimate at the preceding time step. In practical applications where only the state needs to be updated, the term $\boldsymbol{K}(\boldsymbol{x}_n - \boldsymbol{B}\boldsymbol{H}\boldsymbol{\theta}_{n-1|n-1}) = \boldsymbol{C}_\theta \boldsymbol{B}^{\mathrm{T}}\boldsymbol{\omega}$ can be computed without explicitly forming $\boldsymbol{K}$ by solving $(\boldsymbol{B}\boldsymbol{C}_\theta \boldsymbol{B}^{\mathrm{T}} + \boldsymbol{C}_\beta)\boldsymbol{\omega} = (\boldsymbol{x}_n - \boldsymbol{B}\boldsymbol{H}\boldsymbol{\theta}_{n-1|n-1})$, and then multiplying the solution $\boldsymbol{\omega}$ by $\boldsymbol{C}_\theta \boldsymbol{B}^{\mathrm{T}}$. This can be directly transformed into Eq. (1).

To evaluate scalability under a high-dimensional KF workload, we vary the matrix dimension $N$ from 64 to 1024 and jointly solve the $N$+1 right-hand sides required for state and covariance updates, allowing oneMKL and cuSOLVER to reuse a single Cholesky factorization. Digital solvers use FP32 arithmetic, while analog INV uses 24-bit fixed-point precision with comparable accuracy (relative errors on the order of $10^{-8}$). Digital baselines are measured on one Intel Xeon Gold 6330 socket and one NVIDIA RTX 4090, while AMISim estimates analog INV latency and energy. As shown in Fig. 8, the equivalent throughput of all three implementations increases with matrix dimension because larger problems provide greater computational parallelism and amortize fixed execution overheads. The analog INV evaluated using AMISim maintains a clear performance advantage throughout the evaluated range. At $N$=1024, it achieves 3.61× and 12.87× speedups over GPU cuSOLVER and CPU oneMKL, respectively, together with 3.82× and 24.35× higher energy efficiency. This case study demonstrates the capability of AMISim for workload-level assessment of analog INV architectures, including scalability analysis and quantitative performance comparisons with digital solvers.

TABLE II. COMPARISON OF REPRESENTATIVE IN-MEMORY ANALOG COMPUTING MODELING AND EVALUATION FRAMEWORKS. ✓ DENOTES NATIVE OR COMPREHENSIVE SUPPORT, △ DENOTES PARTIAL OR APPLICATION-SPECIFIC SUPPORT, AND — DENOTES NO SUPPORT OR NO REPORTED MODEL.

| Capability | NeuroSim | MNSIM | FADESIM | Ref. [22] | X-Sim | Ref. [43] | AMISim |
|---|---|---|---|---|---|---|---|
| **Crossbar MVM** | ✓ | ✓ | ✓ | ✓ | ✓ | ✓ | ✓ |
| **Global-feedback INV** | — | — | — | — | — | ✓ | ✓ |
| **MVM-based DNN mapping** | ✓ | ✓ | △ | △ | △ | — | — |
| **Joint non-idealities** | ✓ | ✓ | ✓ | ✓ | ✓ | △ | ✓ |
| **Closed-loop timing** | — | — | — | — | — | △ | ✓ |
| **Performance evaluation** | ✓ | ✓ | — | — | — | △ | ✓ |
| **Precise/scalable INV** | — | — | — | — | — | — | ✓ |

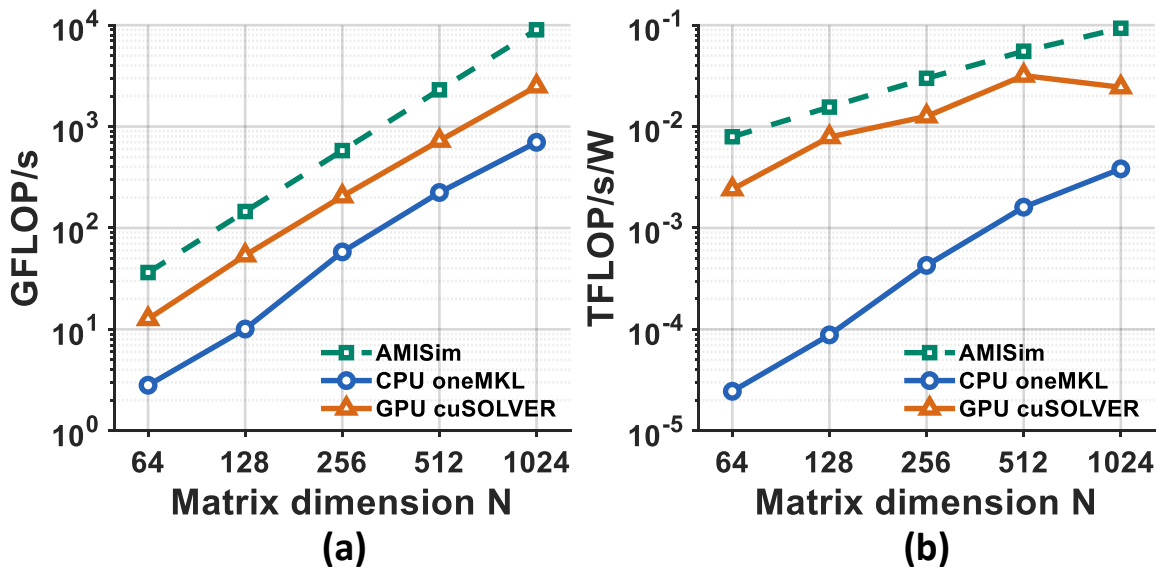

Fig. 8. Equivalent throughput and energy efficiency of the joint Kalman-filtering solve for CPU oneMKL, GPU cuSOLVER, and analog INV evaluated using AMISim.

# VII. CONCLUSION

In this work, we presented AMISim, a circuit-to-system modeling and evaluation framework for high-precision and scalable analog INV architectures. AMISim incorporates device-, interconnect-, and peripheral-level non-idealities into closed-loop circuit equations and integrates the resulting circuit model with HP-INV, BlockAMC, and essential digital modules. The framework supports unified evaluation of computational accuracy, area, latency, and energy from the circuit level to the system level. Validation against SPICE demonstrates accurate output prediction, effective settling-time estimation, and substantial simulation speedups. In the Kalman-filter case study, AMISim estimates that analog INV delivers 12.9× and 3.6× higher throughput and 24.4× and 3.8× higher energy efficiency compared with CPU and GPU baselines, respectively, at comparable solution accuracy. Overall, AMISim provides an efficient tool for early-stage evaluation and design-space exploration of analog INV systems.